\documentclass[a4paper,11pt]{article}
\usepackage{jcappub}
\usepackage{amsmath,amssymb,bm}
\usepackage{booktabs}
\usepackage{multirow}
\usepackage{adjustbox}
\usepackage{graphicx}
\usepackage[numbers,square]{natbib}
\usepackage{hypernat}
\usepackage{hyperref}
\usepackage{orcidlink}
\usepackage{url}

\graphicspath{{figures/}}

\newcommand{\De}{\Delta_e}
\newcommand{\Da}{\Delta_a}
\newcommand{\Dga}{\Delta_{\gamma a}}
\newcommand{\nel}{n_e}
\newcommand{\gad}{\gamma_{\rm ad}}
\newcommand{\Mpc}{\,{\rm Mpc}}
\newcommand{\cmc}{\,{\rm cm}^{-3}}

\newcommand{\mbest}{3.07}

\newcommand{\gBbest}{3.33}

\newcommand{\Brms}{86.7}

\newcommand{\DecMed}{2.28}
\newcommand{\DecLo}{1.64}
\newcommand{\DecHi}{2.71}

\newcommand{\AllMed}{1.45}

\newcommand{\FracRes}{99.9}
\newcommand{\RresMax}{1.71}
\newcommand{\RresMean}{1.08}

\newcommand{\maxAbsDiff}{0.006}
\newcommand{\dmRel}{2\times10^{-5}}
\newcommand{\dgBRel}{2\times10^{-4}}

\newcommand{\BeqSix}{68}

\newcommand{\StackRmsThousand}{0.2}

\newcommand{\BkinTwo}{81}
\newcommand{\BkinThree}{121}
\newcommand{\BkinFive}{202}
\newcommand{\BeqFiveHalf}{38}
\newcommand{\id}{{{\rm d}}}
\newcommand{\gag}{{g_{a\gamma}}}
\newcommand{\BT}{{B_{\rm T}}}
\newcommand{\Ne}{{n_e}}
\newcommand{\Nres}{n_{\rm res}}
\newcommand{\Inu}{{I_{\nu}}}
\newcommand{\Ma}{{m_a}}

\newcommand{\Rfil}{R_{\rm fil}}
\newcommand{\rres}{r_{\rm res}}
\newcommand{\mg}{m_{\gamma}}
\newcommand{\lres}{\ell_{\rm res}}

\title{First evidence for a light axion-like particle  in the CMB}

\author[a]{Amogh Srivastav\,\orcidlink{0009-0006-1163-1600}}
\author[b]{Rishi Khatri\,\orcidlink{0009-0007-9970-7848}}
\author[b]{Subhabrata Majumdar\,\orcidlink{0009-0009-4972-6738}}

\affiliation[a]{Department of Physics, Indian Institute of Technology Bombay, Mumbai}
\affiliation[b]{Department of Theoretical Physics, Tata Institute of Fundamental Research, Mumbai}

\emailAdd{23b1826@iitb.ac.in}
\emailAdd{khatri@theory.tifr.res.in}
\emailAdd{subha@theory.tifr.res.in}

\abstract{We report the first-ever evidence for a light axion-like particle (ALP) in the cosmic microwave background (CMB) data. The spectral shape of the resonant conversion of CMB photons to ALPs is almost indistinguishable from the CMB temperature anisotropies in Planck data. Standard component separation algorithms cannot remove the ALP distortion, which manifests as an anomalous decrement in CMB temperature maps. Resonant conversion of the CMB photons to ALPs explains all qualitative features of the recently reported $3-4\sigma$ temperature decrement signal, including its profile as a function of the impact parameter and its behaviour as a function of the filament density. The ALP mass determines the shape of the temperature profile, while the amplitude of the signal depends on the product of the photon-ALP coupling $g_{a\gamma}$ and the root-mean-square magnetic field at resonance $B_{\rm rms}$. The values of the ALP parameters that best explain all observed features fall in the range  $2.8 \times10^{-14}\lesssim m_a\lesssim 3.5\times 10^{-14}$\,eV and  $2.7\times 10^{-10}\lesssim g_{a\gamma}B_{\rm rms}\lesssim 4.2 \times10^{-10}\,{\rm GeV^{-1}\, nG}$.} 

\begin{document}
\maketitle
\section{Introduction}
\label{sec:intro}

Recent analyses of the Planck cosmic microwave background (CMB) maps \cite{Planck2018IV} have discovered an intriguing anomaly. It has been found that there is an anomalous decrease in the CMB temperature that is correlated with the tracers of the large-scale structure of the Universe \cite{Luparello2023, Hansen2023, Hansen2025a, GarciaLambas2024}.  The decrement is of order $20$--$30\,\mu$K and extends far beyond the virial radii of the galaxies and clusters. 
The observed anomaly was confirmed in independent analysis by \cite{Addison2024}, who, however, reported a much lower statistical significance of the result. The differences in reported significance seem to arise mostly due to the different choice of the range of impact parameters, with \cite{Addison2024} discarding the lowest impact parameter bin. A more recent independent analysis by \cite{cruz2025} also confirms the signal and its main features, such as its presence at large distances from the galaxies, robustness w.r.t. component separation methods, and approximate frequency independence. They concluded that the signal is most likely associated with the large-scale matter distribution.

This anomaly was recently pinpointed to be associated with the large-scale structure filaments \cite{DominguezFeldman2025} with a statistical significance of $>3\sigma$. In particular, the temperature decrement was found to be a function of the impact parameter, the projected distance of the line of sight (LOS) from the filament axis. Moreover, the temperature decrement is larger if the angle between the filament axis and LOS is small compared to the filaments whose axes are at angles close to $90^\circ$ with the LOS. 

There are currently no explanations within the Standard Model or new physics, nor any contributions from CMB systematics or foregrounds, that can account for all the characteristics of this anomaly, in particular the amplitude and the profile as a function of the impact parameter. Since this anomaly is found in the component-separated CMB temperature maps, any new physics that explains this signal can have at most a mild dependence on frequency. Thus, spectral distortions such as the thermal Sunyaev--Zeldovich (tSZ) effect \cite{SZ1969, SZ1972} would have to be ruled out, as the spectral shape deviates strongly from a blackbody spectrum. The amplitude of the tSZ effect is also too small  ($\sim 2\,\mu{\rm K}$) for reasonable assumptions about the filament optical depth and temperature. Also, the signal is detected by stacking many filaments. Thus, any effect that can explain this anomaly will have to add coherently during stacking. This rules out frequency-independent effects such as the kinetic Sunyaev--Zeldovich effect \cite{SZ1972, SZ1980}, which can be either positive or negative, and would cancel out when stacking signals from different randomly moving filaments. The other frequency-independent effects, such as the Rees--Sciama effect \cite{RS1968} or the integrated Sachs--Wolfe (ISW) effect \cite{SW1967}, have too small an amplitude, with the ISW effect also having the wrong sign \cite{Hansen2026}. 

Light pseudoscalars, or axion-like particles (ALPs), appear generically in extensions of the Standard Model \cite[e.g.][]{Svrcek2006, Arvanitaki2010, Marsh2016, DiLuzio2020}. The ALPs interact with photons via a term in the Lagrangian of the form $L_{\rm int} = g_{a\gamma}\, a\,\bm E\cdot\bm B$, which mixes the ALP field ($a$) and the propagating photon field ($\bm E$) in the presence of an external magnetic field $\bm B$ \cite{Sikivie1983, RaffeltStodolsky1988, Anselm1988, Raffelt1999, Raffeltbook}. 
A small fraction of the CMB photons propagating from the last scattering surface to us can get converted into ALPs when passing through regions with magnetic fields, either through photon-ALP oscillations or resonant conversions \cite{Mirizzi2009, Tashiro2013, Mukherjee2018}. Resonant conversion in the magnetised gas of dark-matter halos has previously been proposed as a source of patchy CMB screening. It has been constrained with Planck and unWISE (Wide-field Infrared Survey Explorer) data \cite{Mondino2024, Goldstein2024}. 

\begin{figure}[htbp]
\centering
\includegraphics[width=0.8\textwidth]{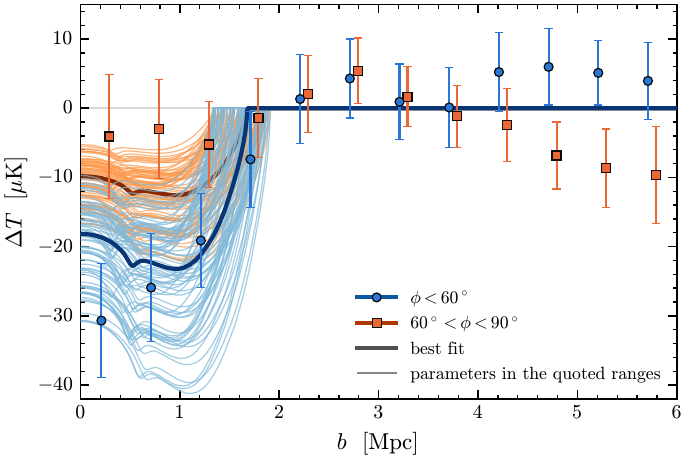}
\caption{Stacked CMB temperature decrement around the densest filaments as a function of the impact parameter $b$, the projected distance of the line of sight from the filament axis, for angles between the filament axis and the LOS in the range $\phi<60^\circ$  (blue) and $60^\circ<\phi<90^\circ$  (orange). Points: observations from  ref.~\cite{DominguezFeldman2025}. Thick lines: best-fit prediction of resonant photon-ALP conversion, $m_a=\mbest\times10^{-14}$\,eV and $g_{a\gamma}B_{\rm rms}=\gBbest\times10^{-10}\,{\rm GeV^{-1}\,nG}$. Thin lines: variation in theory curves as we vary the ALP parameters in the range  $2.8 \times10^{-14}\lesssim m_a\lesssim 3.5\times 10^{-14}$\,eV and  $2.7\times 10^{-10}\lesssim g_{a\gamma}B_{\rm rms}\lesssim 4.2 \times10^{-10}\,{\rm GeV^{-1}\, nG}$.}
\label{fig:mainresult}
\end{figure}

In this work, we show that resonant conversion of the CMB photons to ALPs in the filaments naturally explains all observed features of the signal discovered in \cite{DominguezFeldman2025}, as shown in Fig.~\ref{fig:mainresult}.
We compare the prediction from our theory at the best-fit value of the parameters (thick lines) with data in Fig.~\ref{fig:mainresult}. We also show how the theoretical curves change if we vary $\Ma$ between $2.8\times 10^{-14}~$eV and $3.5\times 10^{-14}$~eV and $\gag B_{\rm rms}$ between  $2.7 \times 10^{-10}~{\rm GeV}^{-1}~{\rm nG}$ and $4.2 \times 10^{-10}~{\rm GeV}^{-1}~{\rm nG}$, indicative of the range where we get a good fit.
We emphasise that we use the filament model, which is derived from the TNG100 simulation of the IllustrisTNG project \cite{Yang2025}, and that it contains no free parameters. The only two free parameters that are fit to the data are the product of the ALP-photon coupling strength and the root-mean-square (rms) magnetic field at resonance ($\gag B_{\rm rms}$) and the ALP mass $\Ma$.  The combination of the natural geometry and profile of the filament obtained from the simulations, together with resonant photon-ALP conversion physics, naturally reproduces the observed properties of the signal. Unlike past limits in the literature, this is the first-ever evidence for an ALP, discovered in the CMB data here.

We first give a brief overview of the photon-ALP resonant conversion physics in a single filament in section~\ref{sec:conversion}. We then show how the stacking changes the signal profile in section~\ref{sec:signal}, fit our model to the data in section~\ref{sec:fit}, compare the result with existing constraints in section~\ref{sec:bounds}, and present our conclusions in section~\ref{sec:conclusions}. We use natural units with $\hbar=c=k_{\rm B}=1$ unless specified otherwise, where $\hbar=h/(2\pi)$, $h$ is the  Planck constant, $c$ is the speed of light in vacuum, and $k_{\rm B}$ is the Boltzmann constant.

\section{Photon-ALP resonant conversion in one filament}
\label{sec:conversion}
\begin{figure}[p]
\centering
\vspace*{-14pt}
\begin{minipage}{\textwidth}
  \centering
  \includegraphics[width=0.95\textwidth, height=0.47\textheight, keepaspectratio,
                   trim=0pt 28pt 0pt 12pt, clip]{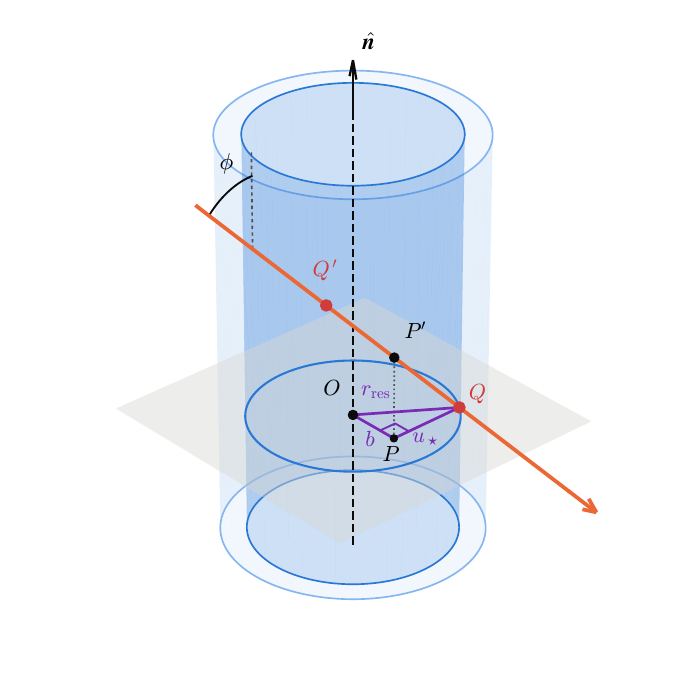}\\[2pt]
  {\small (a)}
\end{minipage}

\vspace{14pt}

\begin{minipage}[b]{0.57\textwidth}
  \centering
  \includegraphics[width=\linewidth, height=0.28\textheight, keepaspectratio]{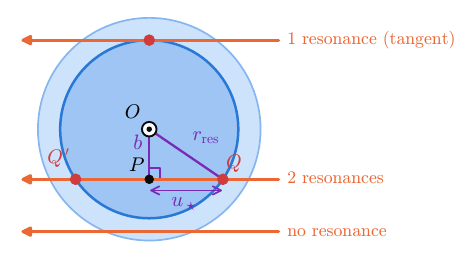}\\[4pt]
  {\small (b)}
\end{minipage}\hfill
\begin{minipage}[b]{0.38\textwidth}
  \centering
  \includegraphics[width=\linewidth, height=0.25\textheight, keepaspectratio]{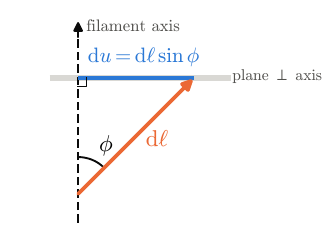}\\[4pt]
  {\small (c)}
\end{minipage}

\vspace{6pt}
\caption{Geometry of a filament segment and a LOS. (a) The filament axis $\hat{\bm n}$ is vertical; the light cylinder is the filament and the dark one the resonance shell, $r=r_{\rm res}$. The LOS (orange) makes an angle $\phi$ with the axis and passes closest to it at $P'$, at distance $b<\rres$ (impact parameter). It crosses the resonance shell at $Q$ and $Q'$. The projection of point $P'$ on the plane perpendicular to the axis makes a right triangle with points $O$ and $Q$, as shown in panel (b). The sides of the right triangle $OPQ$ have length $b$, $u_\star$, and $r_{\rm res}$, so that $r_{\rm res}^2=u_\star^2+b^2$. Also shown in panel (b) are LOS with $b=r_{\rm res}$ and $b>r_{\rm res}$ having one and no resonance points, respectively. (c) A path element ${\rm d}\ell$ along the LOS and its projection ${\rm d}u={\rm d}\ell\,\sin\phi$ onto the plane perpendicular to the axis.}
\label{fig:geometry}
\end{figure}

The photon-ALP system is a well-studied subject \cite{Sikivie1983, RaffeltStodolsky1988, Anselm1988, Raffelt1999, Raffeltbook, Mirizzi2009, Tashiro2013, Mukherjee2018, CDD2026}. We review the physics of photon-ALP resonant conversion relevant to this work in Appendix~\ref{app:alpcal}. In a homogeneous medium,  the photons and ALPs oscillate into each other after traversing a distance $\ell$ with probability $P(\gamma\rightarrow a)=\sin^2(2\theta)\sin^2(\Delta_{\rm osc}\ell/2)$, where $\theta$ is the mixing angle and $\ell_{\rm osc}=2\pi\Delta_{\rm osc}^{-1}$ is the oscillation length. We assume a simple cylindrical geometry for the filament, with the electron density a function only of the radial coordinate, i.e. the distance from the filament axis. This geometry is a good fit to the simulations \cite{Yang2025}. However, we should emphasise that, for resonant conversion, the exact global geometry is not important, and the local density profile (how rapidly the electron density varies along the photon path) around the resonance determines the probability of conversion (see Appendix \ref{app:robust}). The photon travelling through a fully ionised plasma has the effective mass  $m_{\gamma}^2=4\pi\alpha \Ne/m_e$, where $\alpha$ is the fine structure constant, $\Ne$ is the electron density, and $m_e$ is the rest mass of the electron. For a given ALP mass, $m_a$, resonance happens when $m_{\gamma}=m_a$. Thus, for a cylindrical filament, there is a cylindrical shell of radius $r_{\rm res}$ with electron density $n_{\rm res}=m_em_a^2/(4\pi \alpha)$ where the resonance happens. A LOS with impact parameter (minimum distance between the LOS and the filament axis) $b=r_{\rm res}$ intersects this shell tangentially and passes through resonance at a single point along the path. For impact parameter $b<r_{\rm res}$, there will be two resonant points along the LOS. For $b>r_{\rm res}$, there is no resonance (see Fig.~\ref{fig:geometry}).

For a photon passing through a resonance in a medium with a changing electron density, the probability of conversion to an ALP is given at lowest order by the Landau--Zener (LZ) formula \cite{Landau1932, Zener1932, KuoPantaleone1989, Mukherjee2018},
\begin{equation}
  P=1-\exp\Big(-\frac{\pi\gad}{2}\Big),\qquad
  \gad=\frac{4\langle\Dga^2\rangle}{|d\De/d\ell|_{\rm res}},\label{Eq:prob}
\end{equation}
where $\gad$ is the adiabaticity parameter, $\Dga=\gag \BT/2$, $\BT$ is the component of the magnetic field transverse to the line of sight at resonance, $\De=-m_{\gamma}^2/(4\pi\nu)\propto \Ne$, $\nu$ is the frequency of the photon, and $\ell$ is the distance measured along the LOS. We note that this is the probability of conversion for a two-state system in which the linear polarisation of photons is parallel to $\BT$. The polarisation orthogonal to $\BT$ is unaffected. Thus, for the initially unpolarised CMB, $P/2$ gives the decrease in the total intensity. The probability of conversion of photons to ALPs depends on the product of the strength of interaction and the transverse magnetic field ($\gag \BT$) and the gradient of the electron density along the LOS at the resonance, $\Big|\frac{\id \ln\nel}{\id\ell}\Big|_{\rm res}$.  For two resonances with conversion probabilities $P_1, P_2 \ll 1$ that are far apart relative to the typical oscillation length in the intervening medium,  we can simply add the probabilities incoherently. In this regime, we can approximate eq.~\eqref{Eq:prob} as 
\begin{align}
P\approx \frac{\pi\gad}{2} = \frac{2\pi^2\nu \left(\gag\BT\right)^2}{\Ma^2}\left(\left|\frac{\id \ln \Ne}{\id \ell}\right|_{\rres}\right)^{-1}\label{Eq:probapprox},
\end{align}
where we have also used $\mg=\Ma$ at resonance.
Taking into account that only half of the initially unpolarised intensity is affected at each resonance, the total conversion probability is simply $(P_1+P_2)/2$. Since the geometry of our filament has cylindrical symmetry, the gradients at entry and exit would be identical. Thus, the final conversion probability for total CMB intensity is just given by eq.~\eqref{Eq:probapprox} if we replace $\BT$ by the rms of its values at the two resonances, since $P\propto B_{\rm T}^2$. 

\begin{figure}[t]
	\centering
	\includegraphics[width=0.6\textwidth]{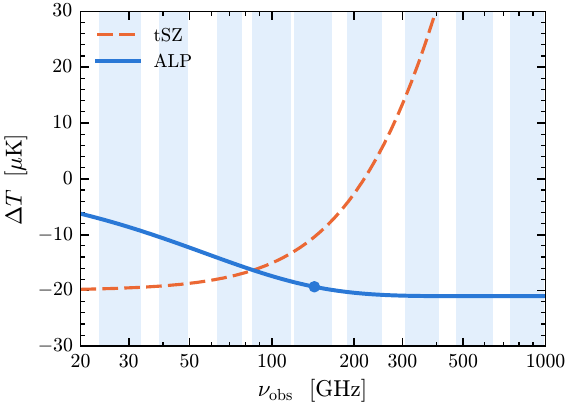}
	\caption{The spectrum of the ALP distortion in CMB temperature units with a temperature decrement of $-19~\mu {\rm K}$ at 143 GHz. Note that the spectrum is almost flat at $\nu\gtrsim 100$~GHz. For comparison, we also show the spectrum of the tSZ effect \cite{SZ1969} with comparable amplitude in the Rayleigh--Jeans region. The blackbody CMB anisotropies have a perfectly flat spectrum in these units. The vertical bands show the Planck frequency channels \cite{Planck2018II, Planck2013IX}.}
	\label{fig:freq}
\end{figure}

The conversion probability in eq.~\eqref{Eq:probapprox} has a frequency dependence of $P(\nu) \propto \nu$. The fractional change in the CMB intensity is $\Delta \Inu/\Inu = -P(\nu)$. Converting to CMB temperature units, we have the change in the CMB temperature due to conversion to ALPs as a function of frequency given by 
\begin{align}
    \frac{\Delta T}{T}&=\left(\frac{\id \ln I}{\id \ln T}\right)^{-1}\frac{\Delta I}{I}\nonumber\\
    &= -P(\nu_0)\frac{\nu}{\nu_0} \frac{1-e^{-x}}{x},
\end{align}
where $x=h\nu/(k_{\rm B} T)$ is the dimensionless frequency, $\nu_0 = 143$~GHz, and $k_{\rm B}$ is the Boltzmann constant. The spectrum is plotted in Fig.~\ref{fig:freq}. We note that to resolve the filament profile in $0.5$~Mpc bins, we need an angular resolution of $20$ arcmin ($10$ arcmin) for filaments at $z=0.02$ ($z=0.04$). The two lowest-frequency channels of the Planck Low Frequency Instrument (LFI) have resolution worse than $20$ arcmin, and only the High Frequency Instrument (HFI) channels (100 GHz or higher) have a resolution of $10$ arcmin or better \cite{plancklfibeams,planckhfibeams}. Thus, for the Planck channels that can resolve the filaments at the required resolution, the ALP conversion spectrum is almost indistinguishable from a flat spectrum i.e. a pure temperature decrement.

We model the radial electron number density profile using the gas profiles for filaments obtained from the TNG100 simulation in \cite{Yang2025}, assuming fully ionised plasma and primordial composition,
\begin{equation}
  \nel(r)=n_{e,0}\big[1+(r/R_{\rm fil})^\alpha\big]^{-3\beta/2},
  \label{eq:profile}
\end{equation}
where $R_{\rm fil}$ gives a measure of the radial size of the filament. The other profile parameters are $n_{e,0}$, the central electron density, and $\alpha,\beta$, which determine the shape of the profile; all three are functions of $R_{\rm fil}$.  We show in the next section that the exact geometry and profile of the filaments are not important, since we stack signals from different filaments. In stacking, the individual profiles are lost. The main feature that determines the stacked profile is the cutoff impact parameter for each filament, beyond which there is no resonance. Irregularities in the filament will also just add `noise' to the profiles, which would get averaged out on stacking (see also Appendix \ref{app:robust}).

Once we have the electron density profile in the filament, we can calculate the gradient of the electron density along the LOS for a given geometry (see Appendix~\ref{app:airy}) and the conversion probability using eq.~\eqref{Eq:probapprox}. We note (see eq.~\eqref{Eq:gradient}) that as $b\rightarrow r_{\rm res}$, the electron density gradient $\Big|\frac{\id \ln\nel}{\id\ell}\Big|_{\rm res}\rightarrow 0$, and the linear approximation to the electron density profile on which the Landau--Zener formula is based is no longer sufficient. We must, therefore, also take into account the higher-order terms in the Taylor series expansion of the electron density as a function of $\ell$ around the resonant point. However, since the linear approximation fails in only a very narrow region around $b = r_{\rm res}$, and we use wide $b$ bins, the effect on the binned results is negligible. We  include the next  higher order term and justify the LZ approximation in Appendix~\ref{app:airy}. In particular, after taking into account the corrections to the LZ formula, we remain in the $P\ll 1$ regime even at $b=\rres$. 

In the LZ approximation, from eqs.~\eqref{Eq:probapprox} and \eqref{Eq:gradient}, we have (for $b\ne \rres$)
\begin{align}
  P = \frac{2\pi^2\nu \left(\gag\BT\right)^2}{\Ma^2} \frac{\rres}{\sqrt{\rres^2-b^2}\sin\phi}\left(\left|\frac{\id\ln \Ne}{\id r}\right|_{\rres}\right)^{-1}\label{Eq:probapprox2}.
\end{align}
For $b\approx \rres$, we use eq. \eqref{Eq:prob}. 

\begin{figure}[t]
\centering
\includegraphics[width=\textwidth]{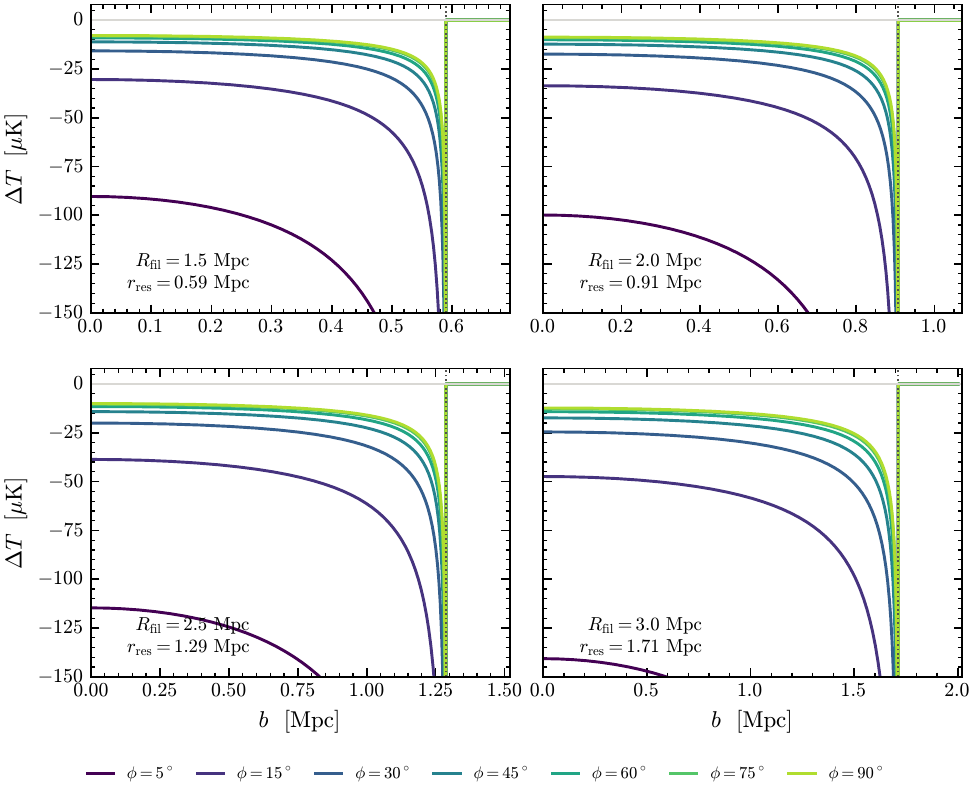}
\caption{Temperature decrement along single sightlines through single filament segments, for four widths and seven orientations for our best-fit values of the ALP parameters. Dotted vertical lines mark $r_{\rm res}$.}
\label{fig:single}
\end{figure}

We note that  $\rres$ and $|{\id\ln \Ne}/{\id r}|_{\rres}$ are just functions of the filament parameters for a given $\Ma$ and therefore constant for a given filament. The dependence on the impact parameter $b$ and the angle of the filament $\phi$ is explicitly given in eq.~\eqref{Eq:probapprox2}.
We show in Fig.~\ref{fig:single} the CMB temperature decrement at 143 GHz as a function of the impact parameter $b$ for filaments with different $R_{\rm fil}$ and $\phi$ with $\gag B_{\rm rms}=\gBbest\times10^{-10}\,{\rm GeV^{-1}\, nG}$. For LOSs with smaller impact parameters, the electron density changes more rapidly along the LOS at resonance compared to LOSs with larger impact parameters, as is also clear from examining eq.~\eqref{Eq:probapprox2}. Thus, the probability of conversion, and hence the magnitude of the CMB temperature decrement, increases with impact parameter until we reach the threshold $b=r_{\rm res}$. At $b>r_{\rm res}$ there is no resonance and the signal drops to zero. Similarly, for the filaments oriented along the line of sight, for small values of $\phi$, the electron density along the line of sight changes slowly and we get a large signal boosted by the $1/\sin\phi$ factor in eq.~\eqref{Eq:probapprox2}. The signal becomes smaller as we increase $\phi$. 

The most important feature of Fig.~\ref{fig:single} is that the cutoff impact parameter $b=\rres$ is a function of filament properties and is different for different filaments. The value of $\rres$ increases from $\approx 0.6~$Mpc for $\Rfil=1.5~$Mpc to $\approx 1.7~$Mpc for $\Rfil=3~$Mpc. Thus, we expect that at small 
impact parameters, almost all filaments in the stacked sample will contribute a non-zero signal. As we increase the impact parameter, we will cross the cutoff for more filaments. For very large impact parameters, only the few largest filaments in the sample would contribute a non-zero signal. This trend overwhelms the profiles of individual filaments, yielding a stacked signal profile whose amplitude decreases with impact parameter, just as seen in the observations.  

\section{The stacked CMB temperature decrement signal}
\label{sec:signal}
The strongest detection of the temperature decrement in observations is on stacking the $10 \%$ densest of the 908 filaments found in the redshift range $0.02 < z< 0.04$ \cite{DominguezFeldman2025}. Each filament is further divided into smaller segments, and these individual segments are stacked in bins of width $\Delta b=0.5~$Mpc in the impact parameter $b$. We use this result as our observed signal to be explained by the photon-to-ALP conversion. To model the filament population, we use the simulation results of \cite{Yang2025}. We take all filament properties from the TNG100 simulation of \cite{Yang2025}. We draw $10^8$ values of the filament width parameter $R_{\rm fil}$ from the TNG100 width distribution (Fig.~4 of \cite{Yang2025}) in the range $0.3\le R_{\rm fil}\le3.0$\, Mpc. The other parameters of the filament model in eq.~\eqref{eq:profile} are deterministic functions of $\Rfil$, obtained from table~1 of \cite{Yang2025} (TNG100 gas profiles) by piecewise cubic Hermite interpolation in $\log\Rfil$. Ref.~\cite{DominguezFeldman2025} selects the densest decile in the linear luminosity density of the galaxies. Wider filaments are denser on average, but with a large scatter. We therefore give each of the $10^8$ filaments a linear stellar-mass density from the TNG100 relation between $\Rfil$ and stellar-mass density, including the scatter (see Appendix~\ref{sec:population}). We retain the $10^7$ highest linear stellar-mass density filaments as the densest decile sample. 

The magnetic fields in the filaments are measured with very poor accuracy. The ALP signal depends on the product of the ALP-photon coupling strength and the rms transverse magnetic field at resonance ($\gag B_{\rm T,rms}$). We assume an isotropic distribution of magnetic field orientation, so that the rms transverse magnetic field is related to the rms total magnetic field ($B_{\rm rms}$) by $B_{\rm T,rms}^2=(2/3)B_{\rm rms}^2$. We use $\gag B_{\rm rms}$ as the free parameter when fitting to observational data. For the purpose of comparison with the constraints on $\gag$ given in the literature, we assume a uniform distribution for the magnetic field at resonance, $B_{\rm res}$, in the range  $10$--$145$\, nG \cite{Carretti2022, Carretti2023, Carretti2025, Vernstrom2021, Pignataro2025}  and assume $\BT=\sqrt{2/3} B_{\rm res}$, giving the rms value of $B_{\rm rms}= 86.7~$nG. There is a large uncertainty associated with the magnetic fields, and radio observations suggest that they could be as large as $500$--$600$~nG \cite{Govoni2019, Brunetti2020}. Thus, our fiducial magnetic field should be taken as a conservative estimate. Since $P\propto\BT^2$, and we assume that magnetic field at fixed density ($\Nres$) is uncorrelated with other parameters, the average over the magnetic fields just gives $\langle \BT^2 \rangle = B_{\rm T,rms}^2 = (2/3)B_{\rm rms}^2$, for a given distribution of magnetic fields. This is equivalent to  simply assigning the transverse magnetic field $\BT_{,\rm rms}$ to each filament.

\begin{figure}[t]
	\centering
	\includegraphics[width=\textwidth]{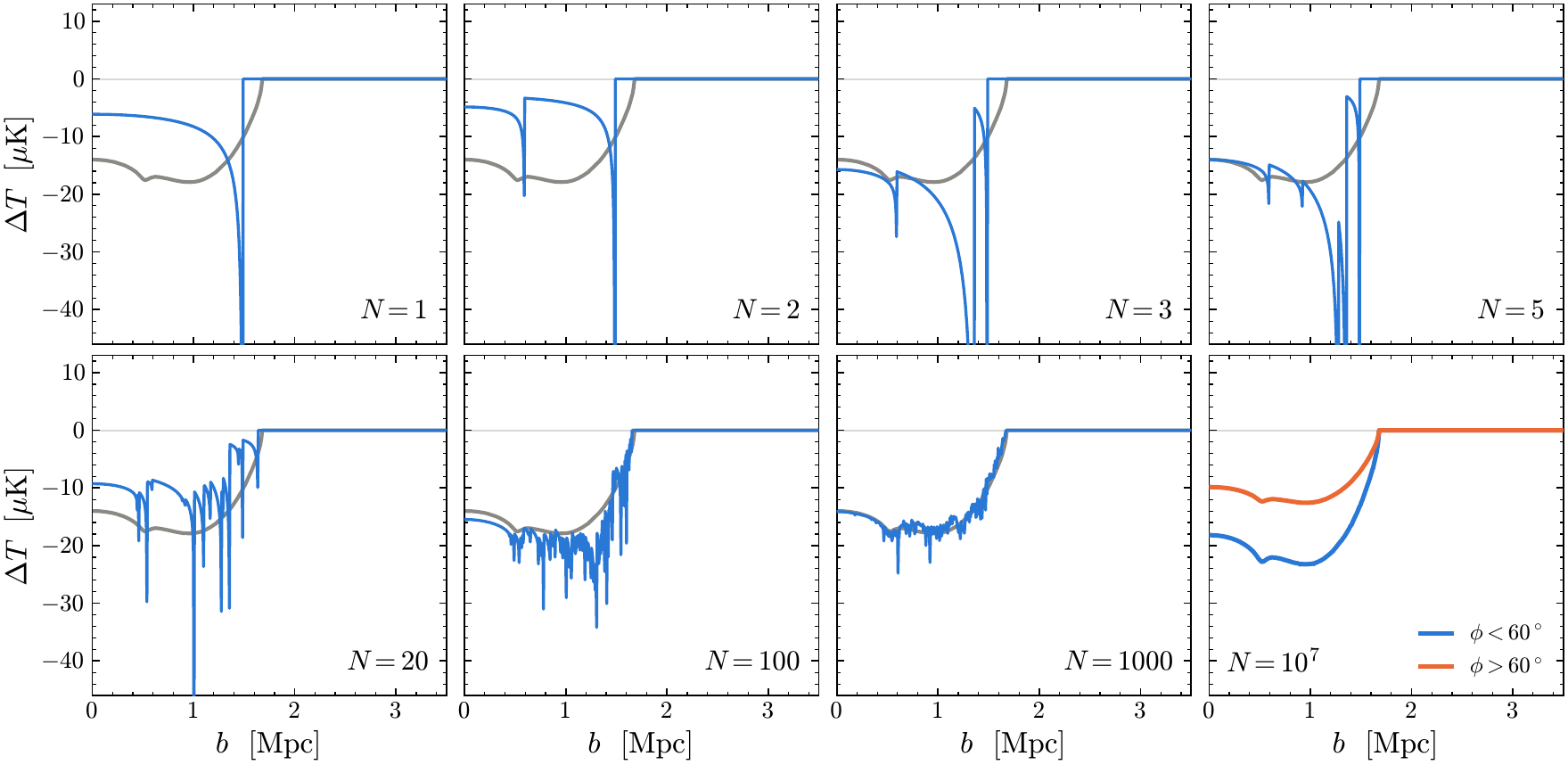}
	\caption{The emergence of the stacked profile as we stack more and more randomly chosen filaments from our mock catalogue of  $10^7$ densest filaments, with isotropically chosen random orientations from the range $5^\circ \le \phi \le 90^\circ$ and magnetic field at resonance density chosen from a uniform distribution in the range $10$--$145$\, nG. Blue: the mean of the first $N$ filaments. Grey: the mean of all $10^7$ filaments of the population.   Last panel: all $10^7$ filaments, split into two bins in $\phi$.}
	\label{fig:stacking}
\end{figure}

Finally, we assume that the filament orientations are isotropic and randomly assign an orientation $\phi$ to each filament in our sample. We include only filaments with $\phi>5^\circ$ for our analysis. For filaments making smaller angles with the LOS, we should take into account the clusters at the end of the filaments, and our simple cylindrical model is not accurate; these filaments make up only $0.8\%$ of an isotropic sample with $\phi<60^\circ$. Thus, we only consider the lines of sight that enter and exit the filament segments without encountering the clusters at the ends of the filaments.

 The CMB temperature decrement is proportional to the probability of conversion $P$ given by eq.~\eqref{Eq:probapprox2}, which is a function of the filament and observation parameters ($b,\phi,\BT,\Rfil$) and the ALP parameters ($\Ma,\gag$).    We calculate the temperature-decrement profiles for each filament in our sample and average them to obtain the stacked signal. We bin the impact parameter $b$ in bins of width $0.5~{\rm Mpc}$, mirroring the observational analysis.

We show in Fig.~\ref{fig:stacking} how the stacked profile emerges from averaging over filament and observational parameters for one choice of the ALP parameters (taken to be our best-fit values). We draw $N$ random filaments from the population of the $10^7$ densest filaments, and assign to each an orientation from an isotropic distribution in the range $5^\circ$--$90^\circ$ and a magnetic field from the aforementioned uniform distribution. In the first panel, we have a single filament. We see that the profile increases with increasing impact parameter, then suddenly drops to zero when the impact parameter exceeds $\rres$ for the filament. As we add more and more filament segments with different $\Rfil$ and thus different $\rres$, the shape of the profile becomes flatter, and the drop to zero at large $b$ becomes more gradual. The largest possible value for $\rres$ is  $r_{\rm res}^{\rm max}=\RresMax$\,Mpc corresponding to   $R_{\rm fil}=3$\,Mpc.  The mean resonance radius of this sample is $\RresMean$\, Mpc. The average over magnetic fields is equivalent to using the rms magnetic field and affects only the overall amplitude of the signal. The average over the filament orientations primarily affects the overall amplitude, with no significant effect on the profile shape. We see that the average profile has already converged at N=1000. After averaging over $0.5$\, Mpc bins, the stack of $N=1000$ segments is within $\StackRmsThousand\,\mu$K rms of the population average.  The last panel shows the results from stacking the full sample of $N=10^7$ filament segments, divided into two sub-samples with $\phi>60^\circ$ and $\phi<60^\circ$. We have assumed that the filament parameters $\Rfil, \BT$, and  $\phi$ are independent of each other.
The small dip at $b\approx 0.5$ is the result of a peaked distribution of  $\rres$ in our filament population model (see Appendix \ref{sec:population}).

\begin{figure}[htbp]
	\centering
	\includegraphics[width=\textwidth]{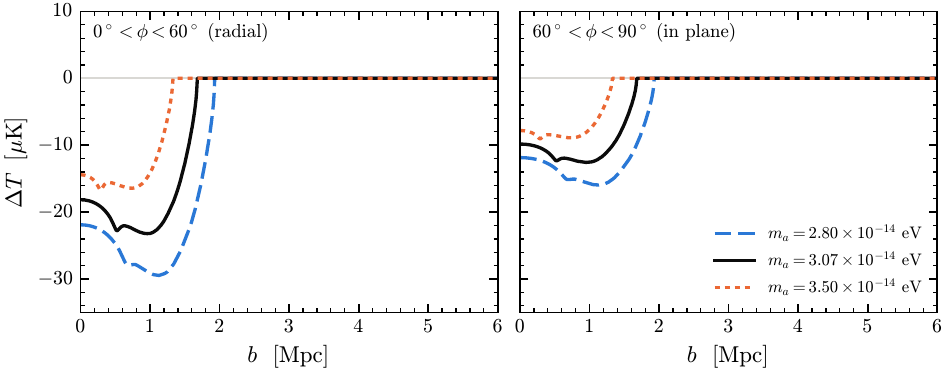}
	\caption{Variation in the stacked profile as we vary $\Ma$, for the best fit and the two ends of the quoted range, with $g_{a\gamma}B_{\rm rms}$ held fixed, for the radial ($\phi<60^\circ$, left) and in-plane ($\phi>60^\circ$, right) samples.}
	\label{fig:mass3}
\end{figure}

We show in Fig.~\ref{fig:mass3} the effect of changing the ALP mass, keeping the coupling and magnetic field ($\gag B_{\rm rms}$) fixed, on the signal profile. As we increase the ALP mass, the resonance occurs at higher electron density, and $\rres$ decreases. Therefore, the signal drops to zero at smaller impact-parameter values. The cutoff impact parameter, for a given filament population, thus determines the ALP mass ($\Ma$) from the data. In contrast, the amplitude of the signal determines the strength of the coupling ($\gag B_{\rm rms}$).

\section{Conversion of CMB photons to ALPs explains the observed CMB temperature decrement}
\label{sec:fit}
\begin{figure}[htbp]
	\centering
	\includegraphics[width=0.49\textwidth]{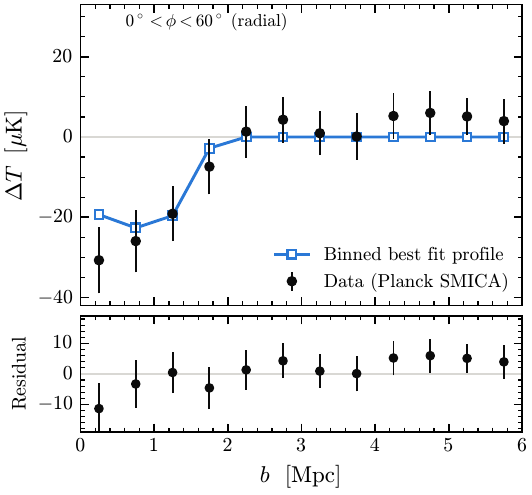}\hfill
	\includegraphics[width=0.49\textwidth]{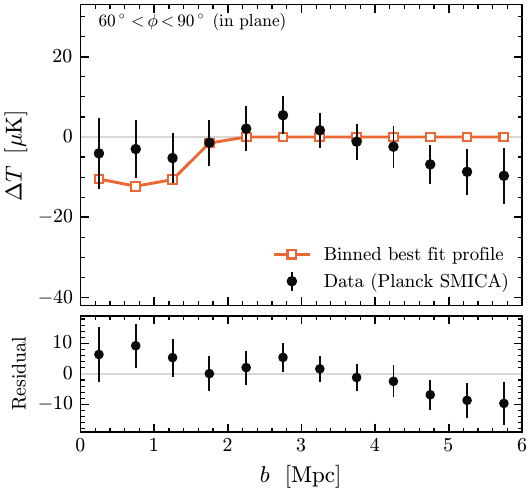}
	\caption{Joint best fit against the radial (left) and the in-plane (right) profiles. Open squares: the prediction in the observed bins, used in the fit, joined by straight lines. Lower panels: residuals. Note that the data points in different $b$ bins are correlated. }
	\label{fig:fitrad}
\end{figure}

We use the results for the densest decile samples in the two orientation bins ($\phi < 60^{\circ}$ and $\phi>60^{\circ}$, hereafter the radial and in-plane samples, respectively) from \cite{DominguezFeldman2025} to fit our model. Since the filament population properties are fixed from simulations, with no free parameters, the only two free parameters of our model are the ALP mass $\Ma$ and the interaction strength $\gag$, the latter being completely degenerate with the rms magnetic field $B_{\rm rms}$ at resonance in the filaments. We therefore use the product $A=\gag B_{\rm rms}$ while fitting the model to the observations. We jointly fit the  $\phi < 60^{\circ}$ and $\phi>60^{\circ}$ profiles, with 12 bins in $b$ for each. We note that the data points extracted from figures in \cite{DominguezFeldman2025} that we use for our fit are highly correlated \cite{Hansen2025a, DominguezFeldman2025}. We assume they are uncorrelated to find the best-fit values. However, obtaining accurate error bars and assessing the statistical significance of the detection would require a more detailed analysis, which we leave for future work. Our best-fit values for ALP parameters are 
\begin{align}
  m_a&=\mbest\times10^{-14}\ {\rm eV}\label{eq:mbest}\\
  g_{a\gamma}B_{\rm rms}&=\gBbest\times10^{-10}\ {\rm GeV^{-1}\,nG}\label{eq:gBbest},
\end{align}
with the approximate range indicated by the $1\sigma$ region of our fit to be  
\begin{align}
2.8 \times10^{-14}\lesssim m_a&\lesssim 3.5\times 10^{-14}\,{\rm eV} \label{eq:mrange}\\  
2.7\times 10^{-10}\lesssim g_{a\gamma}B_{\rm rms}&\lesssim 4.2 \times10^{-10}\,{\rm GeV^{-1}\, nG} \label{eq:gBrange}.
\end{align}
 We compare our best-fit model with data in Fig.~\ref{fig:fitrad}. 
 We note that if the data points in Fig.~\ref{fig:fitrad} were uncorrelated, this would correspond to a $5\sigma$ detection. Since positive correlations between neighbouring bins reduce the significance of a smooth signal, we expect this to be an upper bound on the statistical significance for the presence of the ALPs. The data points in the lowest $b$ bins have an individual statistical significance of $>3\sigma$ \cite{DominguezFeldman2025}, which we take as the lower bound on statistical significance.

\begin{figure}[htbp]
\centering
\begin{minipage}{0.49\textwidth}\centering
\includegraphics[width=\linewidth]{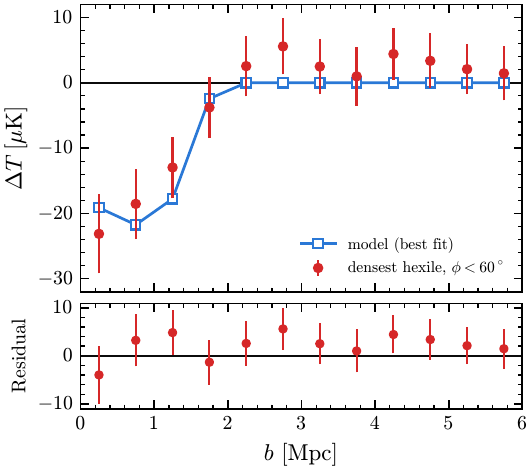}\\
(a)
\end{minipage}\hfill
\begin{minipage}{0.49\textwidth}\centering
\includegraphics[width=\linewidth]{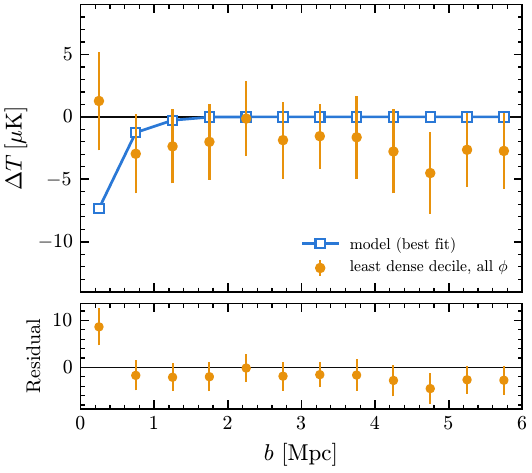}\\
(b)
\end{minipage}
\caption{Model predictions at the best fit of the densest-decile profiles (open squares: the prediction in the observed bins, joined by straight lines) against two other samples of ref.~\cite{DominguezFeldman2025}. (a) Densest hexile with $\phi<60^\circ$. (b) Least dense decile with all orientations. Lower panels: residuals.}
\label{fig:othersamples}
\end{figure}

We compare the ALP model with two other samples of ref.~\cite{DominguezFeldman2025} which include additional filaments not used in our fit.  The densest hexile of radially oriented filaments in our mock catalogue of $10^8$ filament segments ($\phi<60^\circ$; fig.~7 of ref.~\cite{DominguezFeldman2025}) has a median width of $2.21$~Mpc. The predicted decrement follows the observed profile in every bin (Fig.~\ref{fig:othersamples}a). The least dense decile, with no restriction on orientation (fig.~4 of ref.~\cite{DominguezFeldman2025}), consists of thin filaments, with a median width of $0.71$\, Mpc, only $63\%$ of which in our mock catalogue reach the resonance density. The predicted decrement is therefore confined to the innermost bin, $\Delta T\simeq-7.4\,\mu$K, and vanishes beyond $b\simeq1$\, Mpc. In the observed profile, the innermost bin lies above this prediction, and there is no clear decrement at larger $b$ (Fig.~\ref{fig:othersamples}b).

\section{Constraints on ALPs from other experiments}\label{sec:bounds}
\begin{figure}[t]
	\centering
	\includegraphics[width=0.8\textwidth]{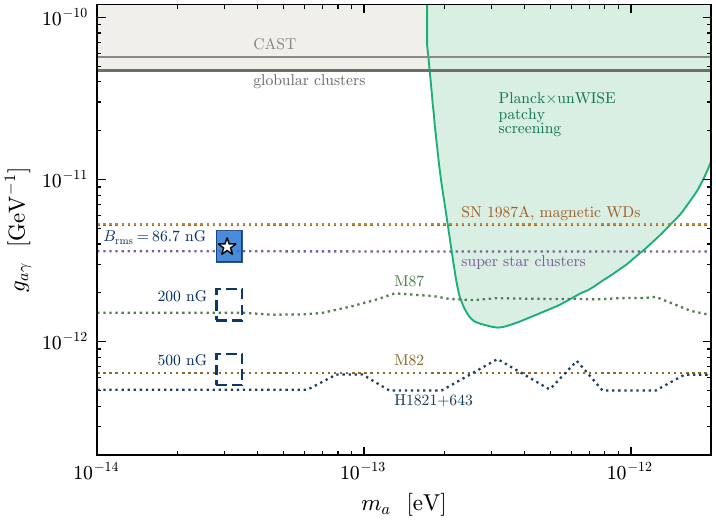}
	\caption{The ranges of $\Ma$ and $g_{a\gamma}B_{\rm rms}$ from eqs.~\eqref{eq:mrange} and \eqref{eq:gBrange} (blue box), with the coupling inferred for $B_{\rm rms}=\Brms$\,nG; the star marks the best fit. Dashed boxes: the same ranges for $B_{\rm rms}=200$ and $500$\,nG. Other curves show existing upper limits on $\gag$ from other experiments. Shaded grey: the laboratory and stellar-evolution bounds from CAST \cite{CAST2017, CAST2024} and globular clusters \cite{Dolan2022}. Dotted lines: bounds that rely on modelling astrophysical magnetic fields, from SN\,1987A \cite{HoofSchulz2023}, magnetic white-dwarf polarisation \cite{Dessert2022MWD}, super star clusters \cite{Dessert2020SSC}, and X-ray observations of M87 \cite{Marsh2017}, M82 \cite{NingSafdi2025} and H1821+643 \cite{SiskReynes2022}. Green: the Planck$\times$unWISE patchy-screening constraint \cite{Goldstein2024}. Upper limits are taken from the publicly available repository AxionLimits \cite{AxionLimits}.}
	\label{fig:bounds}
\end{figure}

Our analysis of the CMB data toward filaments yields a measurement of the ALP mass and a combined measurement of the product of the coupling and the magnetic field. To compare with existing constraints on $\gag$, we need an independent measurement of the magnetic field. Current observations of magnetic fields in the filaments are highly uncertain. This caveat also applies to many other existing astrophysical constraints that assume magnetic fields to derive constraints on $\gag$. We show the constraints applicable to our mass range of interest in Fig.~\ref{fig:bounds}, along with our measurement assuming rms magnetic field strengths of $86.7$ nG, $200$ nG, and $500$ nG. We show the constraints (upper limits on the coupling $\gag$) that require modelling of the astrophysical magnetic fields as dotted lines.

A repository of existing constraints on ALPs is publicly available at \cite{AxionLimits}. The resonant conversion of CMB photons to ALPs inside dark matter halos was considered in \cite{Mondino2024} and used to constrain ALPs in \cite{Goldstein2024}. Since the electron density inside halos is higher than in the filaments, these constraints only apply to $\Ma \sim 10^{-13}$--$10^{-12}$~eV. The most robust constraints for $\Ma < 10^{-13}~$eV come from the CERN Axion Solar Telescope (CAST) experiment \cite{CAST2017, CAST2024}, based on the well-understood solar model, and from the cooling of globular cluster stars \cite{Dolan2022,ayala2014}. These rely on our understanding of the Sun and stellar evolution, with the Primakoff effect \cite{primakoff, Sikivie1983, RaffeltStodolsky1988} producing ALPs inside stars. These constraints are shown as a shaded grey region in Fig.~\ref{fig:bounds}. The other astrophysical constraints require modelling of the astrophysical magnetic fields in galaxies, stars, and compact objects, which are highly uncertain. We show these constraints as dotted curves, and they may need to be revisited in light of the current work. The constraints from supernova SN\,1987A use reconversion of ALPs produced in the proto-neutron star core back to photons in the Galactic magnetic field \cite{HoofSchulz2023} or the progenitor star magnetic field \cite{Manzari2024}. These constraints, however, depend on knowledge of the Galactic magnetic fields along the line of sight to the supernova or the progenitor magnetic fields, as well as on the modelling of the supernova itself, all of which are highly uncertain. The constraints from the conversion of ALPs produced in the white dwarfs to X-rays in the white dwarf magnetic fields \cite{Dessert2022} and/or the conversion of optical photons emitted from the white dwarf surface into ALPs \cite{Dessert2022MWD, Benabou2025} are subject to uncertainties in modelling the white dwarf magnetic fields. The constraints from ALPs produced in stars and their conversion to photons in the Galactic magnetic fields \cite{Dessert2020SSC} also depend on modelling the magnetic fields along the line of sight. The conversion of photons into ALPs in galactic magnetic fields will result in distortions of galaxies' X-ray spectra. These constraints \cite{Marsh2017, NingSafdi2025, SiskReynes2022}, although they seem to be the most stringent, also have the largest uncertainty in modelling the magnetic fields in the external galaxies. There is no Faraday rotation measure for H1821+643, and the magnetic field is inferred from other clusters and from turbulence - equipartition arguments through an adopted plasma beta $\beta_{\rm pl}$ (the ratio of thermal to magnetic pressure). Similarly, the coherence length is borrowed from Abell 2199 and scaled by cluster mass. For M87, the limit varies by about a factor of two across field models consistent with the available rotation measures. In particular, these studies rely on ALP-induced features in the X-ray spectrum, which depend on detailed modelling of the magnetic fields in the galaxies and the intracluster medium (ICM), since they focus on the non-resonant conversion of ALPs in their analysis. Non-detection of such features may indicate a magnetic field configuration that does not produce detectable spectral features, rather than the absence of ALPs. 


We have assumed a fiducial value of $B_{\rm rms}=86.7~$nG for our main results. However, the magnetic field in the filaments can easily be a few times higher. We also note that we are considering the densest/thickest $10\%$ of the filaments, in which the magnetic fields are expected to be above average. This argument can be justified using thermal equipartition considerations (see Appendix~\ref{sec:equipartition}). Radio observations of the bridges joining the galaxy clusters also suggest that magnetic fields in the dense filaments could be as high as $500$--$600$~nG \cite{Govoni2019, Brunetti2020}. The dashed boxes in Fig.~\ref{fig:bounds} show the inferred ranges if we take the rms magnetic field strength to be $200$~nG (upper box) or $500$~nG (lower box). We should emphasise that the resonant conversion of photons to ALPs proposed in this work depends only on the strength of the local magnetic field at the specific spatial point where the resonance happens. The local rms $B$ can plausibly be well above the average magnetic field if the volume filling factor of strong fields is low.

\section{Conclusions}
\label{sec:conclusions}
We have shown that the resonant conversion of the CMB photons into ALPs in the magnetised gas of cosmic filaments can account for the anomalous temperature decrement correlated with the large-scale structure filaments recently observed in the Planck CMB maps \cite{DominguezFeldman2025}. Intriguingly, the physics of resonant conversion of photons to ALPs, along with the properties of filaments inferred from simulations \cite{Yang2025}, naturally explains all features of the observed signal, including the signal (temperature decrement) profile as a function of the impact parameter and the behaviour of the signal with the density and orientation of filaments, with just two free ALP parameters, $\Ma$ and $\gag B_{\rm rms}$, with values in the ranges
\[
m_a=(2.8\mbox{--}3.5)\times10^{-14}\,{\rm eV},
\qquad
g_{a\gamma}B_{\rm rms}
=
(2.7\mbox{--}4.2)
\times10^{-10}\,{\rm GeV^{-1}\,nG}.
\]

Although the conversion to ALPs produces spectral distortion, the spectrum of the distortion is almost flat in the main channels of the Planck experiment that resolve the filaments ($\nu \ge 100$~GHz). It is thus almost indistinguishable from temperature anisotropies. This feature explains why the signal appears in Planck's component-separated temperature anisotropy maps. The signal is also robust to the details of the modelling of the filament (see Appendix~\ref{app:robust}), in particular to the inhomogeneous distribution of gas in the filaments. This robustness is a particular feature of resonant conversion, which depends only on the local conditions in the filament at the resonant points along the photon path, not on the filament's detailed structure.

For the fiducial field $B_{\rm rms}=\Brms$\,nG, the inferred coupling is in the range $g_{a\gamma}=(3.1$--$4.8)\times10^{-12}\,{\rm GeV}^{-1}$. It is allowed by the CAST and globular cluster limits on ALPs but violates some of the astrophysical constraints. We note that the violated constraints pertain to the modelling of magnetic fields in astrophysical objects such as stars, supernovae, galaxies, and galaxy clusters. Taking into account the uncertainties in astrophysical magnetic fields relaxes these constraints.

Our results motivate a more careful scrutiny of the CMB temperature decrement anomaly and the ALP explanation, including all filaments, not just the densest, and a more detailed statistical analysis using simulations. A CMB experiment more sensitive than Planck and with more frequency channels will be able to distinguish the ALP signal spectrum from the CMB temperature anisotropies and test the ALP interpretation. We also need higher angular resolution to resolve the filaments in greater detail. In addition, the signal from a single filament would be highly polarised, providing another test that could confirm or reject the ALP explanation of the anomaly. We note that, apart from this work, no other explanation for this anomaly has been proposed. Even though we are working with ALPs, a scalar or vector particle that mixes with photons and can undergo resonant conversion can equally well explain the currently observed signal. Detection of the signal from individual filaments, including polarisation information, in future experiments would help distinguish between these competing models.

\acknowledgments
This work is supported by the Department of Atomic Energy, Government of India, under Project Identification Number RTI-4012. We would also like to thank Ajay Salve and Kapil Ghadiali for computational support. We also thank Tuhin S. Roy and Sutirtha Mukherjee for useful discussions.

\bibliographystyle{JHEP}
\bibliography{refs}
\clearpage

\appendix
\section{Review of photon-ALP mixing}\label{app:alpcal}
The interaction $\mathcal L\supset g_{a\gamma}\, a\,\bm E\cdot\bm B$ mixes the ALP with the photon polarisation state parallel to the component $\bm B_{\rm T}$ of the field transverse to the direction of propagation. For a photon of energy $\omega=2\pi \nu$ in the local rest frame of the plasma 
travelling along $\ell$, the two states obey
\cite{RaffeltStodolsky1988,Mukherjee2018}
\begin{equation}
  \left[\omega+\begin{pmatrix}\De&\Dga\\ \Dga&\Da\end{pmatrix}+i\partial_\ell\right]
  \begin{pmatrix}A_\parallel\\ a\end{pmatrix}=0,
  \label{eq:schrodinger}
\end{equation}
with the mixing matrix elements defined as
\begin{equation}
  \De=-\frac{\omega_{\rm pl}^2}{2\omega},\qquad
  \Da=-\frac{m_a^2}{2\omega},\qquad
  \Dga=\frac{g_{a\gamma}B_{\rm T}}{2},\qquad
  \omega_{\rm pl}^2=\frac{4\pi\alpha\,\nel}{m_e}.
  \label{eq:mixing}
\end{equation}
The diagonal components of the mixing matrix are set by the photon ($m_{\gamma}\equiv \omega_{\rm pl}$) and the ALP masses, while the off-diagonal components determine the mixing angle.  In natural Heaviside--Lorentz units, $1\,{\rm G}=1.9535\times10^{-2}\,{\rm eV}^2$ and
$1\,{\rm eV}=1.5637\times10^{29}\,\Mpc^{-1}$, so that
\begin{align}
  \De&=-2.6\times10^{6}\,\Big(\frac{\nel}{10^{-5}\cmc}\Big)\Big(\frac{100\,{\rm GHz}}{\nu}\Big)\,\Mpc^{-1},\\
  \Da&=-1.9\times10^{4}\,\Big(\frac{m_a}{10^{-14}\,{\rm eV}}\Big)^{2}\Big(\frac{100\,{\rm GHz}}{\nu}\Big)\,\Mpc^{-1},\\
  \Dga&=15.3\,\Big(\frac{g_{a\gamma}}{10^{-11}\,{\rm GeV}^{-1}}\Big)\Big(\frac{B_{\rm T}}{\mu{\rm G}}\Big)\,\Mpc^{-1}.
\end{align}
 The  photon oscillates into an ALP after traversing a distance $\ell$ in a homogeneous medium with probability
 \begin{align}
 P(\gamma\rightarrow a)=\sin^2(2\theta)\sin^2(\Delta_{\rm osc}\ell/2),
 \end{align}
 where $\theta$ is the mixing angle defined by 
 \begin{align}
     \cos(2\theta)&=\frac{\Da-\De}{\Delta_{\rm osc}}\nonumber\\
     \Delta_{\rm osc}^2&=\left(\Da-\De\right)^2+4\Dga^2.
 \end{align}
 The oscillation length is defined to be  $\ell_{\rm osc}=2\pi\Delta_{\rm osc}^{-1}$.
The rest frame frequency ($\nu$) is related to the observed frequency ($\nu_{\rm obs}$) by $\nu=\nu_{\rm obs}(1+z)$, where $z$ is the redshift of the filament. We note that for the filaments considered in this paper, $z\ll 1$, and $\nu\approx \nu_{\rm obs}$ (taking into account the width of the Planck frequency bands).
 
The mixing is resonant when $\De=\Da$, i.e. when the photon mass (plasma frequency) equals the ALP mass. For a given ALP with mass $\Ma$, the electron density for resonance is given by
\begin{equation}
  n_{\rm res}=\frac{m_e\,m_a^2}{4\pi\alpha}
  =7.25\times10^{-6}\Big(\frac{m_a}{10^{-13}\,{\rm eV}}\Big)^2\cmc,
  \label{eq:nres}
\end{equation}
and this is independent of frequency. Thus, for $m_a\sim$ a few $\times10^{-14}$\,eV, the resonance is at
electron number densities typical of the large-scale structure filaments.

\subsection{Photon to ALP conversion in an inhomogeneous medium: weak mixing and resonance}
We start from the evolution equation~\eqref{eq:schrodinger} along the LOS and work to first order in $\Dga$, which is valid as long as the conversion probability stays small, $P\ll1$ \cite{RaffeltStodolsky1988}. The zeroth-order solution ($\Dga=0$) is a plane wave for photons with unit amplitude   ($A_\parallel=\exp[i\int(\omega+\De)\,\id\ell]$) and no ALPs ($a=0$). Substituting the zeroth-order solution in eq.~\eqref{eq:schrodinger} we obtain the solution at first order for the conversion probability from photons to ALPs  \cite{RaffeltStodolsky1988}
\begin{equation}
  P(\gamma\rightarrow a)=|a|^2=\bigg|\int_{-\infty}^{\infty}\Dga(\ell)\,e^{i\Phi(\ell)}\,\id\ell\,\bigg|^2,\qquad
  \Phi(\ell)=\int^{\ell}_0\big[\De(\ell')-\Da\big]\,\id\ell' ,
  \label{eq:weakmix}
\end{equation}
where $\Phi$ is the accumulated relative phase difference between the photon and the ALP waves, and $\ell=0$ in the above equation refers to an initial point far from resonance where the solution to the ALP-photon system is given by the zeroth-order solution. Resonance happens when $\De-\Da=0$. Away from the resonance, $\De-\Da$ is large, and the integrand oscillates rapidly,  contributing negligibly to the integral. The non-zero contribution comes only from near the resonance  ($\id\Phi/\id\ell=\De-\Da=0$), where the phase is stationary, allowing the ALP amplitude to build up. Therefore, we need $\De-\Da$ only in the neighbourhood of the resonance shell in order to calculate the conversion probability when a photon passes resonance along the LOS. Since $\De\propto\nel$ and resonance ($\De=\Da$) occurs at the point $\ell=\lres$ along the LOS where $\nel(\lres)=n_{\rm res}$, we have
\begin{equation}
  \De(\ell)-\Da=\Da\Big(\frac{\nel(\ell)}{n_{\rm res}}-1\Big).
\end{equation}

The phase depends on $\ell$ only through $\De(\ell)\propto\Ne(\ell)$. We therefore expand the electron density in a Taylor series around $\lres$,
\begin{align}
\Ne(\ell)=n_{\rm res}+\left.\frac{\id \Ne}{\id \ell}\right|_{\lres}\left(\ell-\lres\right)+\left.\frac{1}{2}\frac{\id^2\Ne}{\id \ell^2}\right|_{\lres}\left(\ell-\lres\right)^2 + ~{\rm higher~order~terms}.\label{eq:taylor}
\end{align}
Keeping only the first-order term in eq.~\eqref{eq:taylor}, we directly obtain the Landau--Zener approximation eq.~\eqref{Eq:probapprox} from eq.~\eqref{eq:weakmix}. If we also keep the second-order (curvature) term in eq.~\eqref{eq:taylor}, the phase $\Phi$ becomes a cubic polynomial in $\ell$. Taking $\Dga$ constant over the small region near resonance that contributes to the integral, we get the conversion probability in terms of the Airy function as,
\begin{equation}
 P(\gamma\rightarrow a)=4\pi^2\,\Dga^2\left(\frac{2n_{\rm res}}{|\Da|\,|\Ne''|}\right)^{2/3}{\rm Ai}^2\!\left(-\left(\frac{|\Da|}{2n_{\rm res}}\right)^{2/3}\frac{|\Ne'|^2}{|\Ne''|^{4/3}}\right),
 \label{eq:PAiryTaylor}
\end{equation}
where we are denoting the derivatives of $\Ne(\ell)$ w.r.t.\ $\ell$ by a prime ($\left.\frac{\id \Ne}{\id \ell}\right|_{\lres}\equiv \Ne', \left.\frac{\id^2\Ne}{\id \ell^2}\right|_{\lres}\equiv \Ne''$). We will refer to this solution as the corrected LZ solution.

\subsection{Accuracy of the Landau--Zener approximation}
\label{app:airy}
The geometry of the filament and the LOS is shown in Fig.~\ref{fig:geometry}(a), and the projection of the LOS onto the plane perpendicular to the filament axis is shown in Fig.~\ref{fig:geometry}(b). The projection $\id u$ of an infinitesimal line element $\id \ell$ along the LOS onto the plane perpendicular to the filament axis is given by
\begin{align}
|\id u| = |\id \ell| \sin \phi,\label{Eq:du}
\end{align}
where $\phi$ is the angle the filament axis makes with the LOS. The impact parameter $b$ is the projected distance between the filament and the LOS. Let $P'$ be the point on the LOS closest to the filament axis, at distance $b$, and $P$ its projection along the axis. For any point on the LOS, at distance $r$ from the filament axis, the projection onto the plane perpendicular to the axis gives a right triangle with legs $b$ and $u$ and hypotenuse $r$, where $u$ is the length of the projection of the LOS segment from $P'$ to that point (the segment itself has length $u/\sin\phi$). Hence
\begin{align}
   r^2=u^2+b^2. \label{Eq:rub}
\end{align}
Fig.~\ref{fig:geometry}(a) shows this triangle, $OPQ$, at the resonance point $Q$, where the LOS crosses the shell $r=\rres$ and $O$ is the point on the axis in the plane of the triangle: there $u=u_\star$, with $u_\star=\sqrt{\rres^2-b^2}$, and the second resonance point $Q'$ is at $u=-u_\star$.

The photon-to-ALP conversion probability in the Landau--Zener approximation (eq.~\eqref{Eq:prob}) depends on the gradient of the electron density along the line of sight at resonance, which we can calculate from the filament profile eq.~\eqref{eq:profile} using eqs.~\eqref{Eq:du} and \eqref{Eq:rub} to do the change of variables from $\ell$ to $r$ as
\begin{align}
\left.\frac{\id \ln \Ne}{\id \ell}\right|_{\rres}=\left.\frac{\id \ln \Ne}{\id u}\sin\phi\right|_{\rres}=\frac{\sqrt{\rres^2-b^2}\sin\phi}{\rres}\left.\frac{\id\ln \Ne}{\id r}\right|_{\rres}.\label{Eq:gradient}
\end{align}
The gradient is evaluated at the resonance point $\rres(\Rfil,n_{e,0},\alpha,\beta,\Ma)$, which is a function of the profile parameters for a given $\Ma$. The gradient $\frac{\id\ln \Ne}{\id \ell}|_{\rres}$ evaluated at $r=\rres$ is, thus, also a function only of the filament profile parameters, the impact parameter $b$, the angle $\phi$, and $\Ma$. The probability of photon-to-ALP conversion and, therefore, the CMB temperature decrement is a function of these parameters in addition to the ALP parameters $\Ma$ and $\gag\BT$.

The Landau--Zener formula, eq.~\eqref{Eq:prob}, approximates the difference of the diagonal elements of the mixing matrix, $\De-\Da$, as a linear function of the distance $\ell$ along the LOS near each resonance, with the slope $|\id\De/\id\ell|_{\rm res}$ \cite{Landau1932, Zener1932, KuoPantaleone1989}. By eq.~\eqref{Eq:gradient}, this slope vanishes as $b\to\rres$: the two resonance points on the LOS approach each other and merge where the LOS touches the resonance shell, and eq.~\eqref{Eq:probapprox2} diverges as $(\rres^2-b^2)^{-1/2}$ while the conversion probability of eq.~\eqref{Eq:prob} $\rightarrow 1$. The Landau--Zener approximation is not valid in this limit, and we should correct it by including the second-order curvature term in the Taylor series expansion of $\De-\Da$ around the resonance \cite{KuoPantaleone1989, LehtoSuominen2012}. Since we are working in the limit $P(\gamma \rightarrow a)\ll 1$, we can use the perturbative first-order solution including the curvature term, eq.~\eqref{eq:PAiryTaylor}.   

\begin{figure}[t]
\centering
\includegraphics[width=0.7\textwidth]{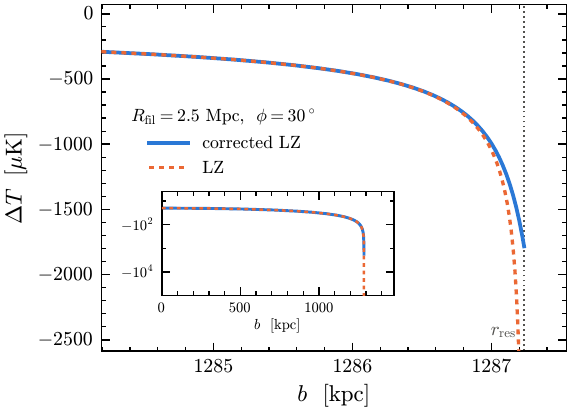}
\caption{Temperature decrement along single sightlines through one segment ($R_{\rm fil}=2.5$\, Mpc, $\phi=30^\circ$, $B_{\rm res}=B_{\rm rms}$, best fit), in the Landau--Zener treatment (dotted) and the corrected treatment (solid). Main panel: the last $3$\, kpc before tangency; the vertical dotted line marks $b=\rres$. Inset: $\Delta T$ in $\mu$K over the whole profile, on a logarithmic scale.}
\label{fig:A2}
\end{figure}

\begin{figure}[htbp]
\centering
\includegraphics[width=0.6\textwidth]{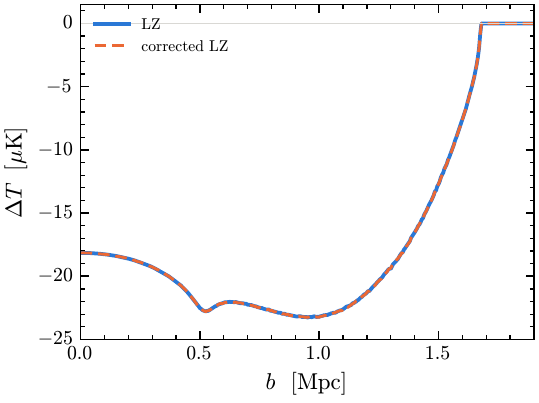}
\caption{Unbinned stacked profile of the filament population with $\phi<60^\circ$ at the best fit, $m_a=\mbest\times10^{-14}$\,eV and $g_{a\gamma}B_{\rm rms}=\gBbest\times10^{-10}\,{\rm GeV^{-1}\, nG}$, in the Landau--Zener treatment (solid) and the corrected treatment (dashed). The two curves coincide at all $b$.}
\label{fig:A1}
\end{figure}

The conversion probability with the corrected LZ solution, eq.~\eqref{eq:PAiryTaylor}, is shown in Fig.~\ref{fig:A2} and compared with the LZ approximation eq.~\eqref{Eq:prob}. The corrected probability remains $\ll 1$ even at $b=\rres$ and reduces to the LZ approximation away from that value.  We also see from Fig.~\ref{fig:A2} that the two solutions differ only in an extremely narrow region of $\sim0.2$~kpc around $b=\rres$. The effect on the stacked profile is negligible, as shown in Fig.~\ref{fig:A1}, as stacking reduces the importance of individual profiles. Since we bin the profiles and use very wide $0.5$~Mpc bins for comparison with observations, the binned profile is unaffected, and the LZ approximation is sufficient and accurate.

We repeated the full analysis of section~\ref{sec:fit} with the corrected treatment, in which the prediction is exactly proportional to $(g_{a\gamma}B_{\rm rms})^2$, so that the field distribution enters only through $B_{\rm rms}$. Fig.~\ref{fig:A1} compares the stacked profiles of the whole population. The two treatments differ by at most $\maxAbsDiff\,\mu$K in any bin, and the fitted parameters by fractions of $\dmRel$ in $m_a$ and $\dgBRel$ in $g_{a\gamma}B_{\rm rms}$.

\clearpage

\begin{figure}[htbp]
\centering
\includegraphics[width=0.60\textwidth]{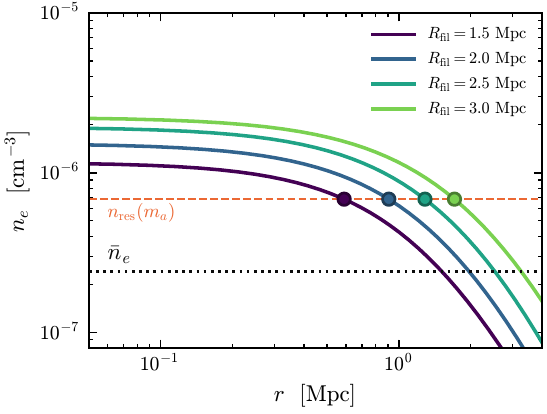}
\caption{Electron density ($n_e$) as a function of $r$ for four filament widths $R_{\rm fil}$. The dashed orange line is the resonance density $n_{\rm res}$ for the best-fit ALP mass, $m_a=\mbest\times10^{-14}$\,eV, and the circles mark the resonance radius $r_{\rm res}$ where each profile crosses it. The dotted black line is the mean electron density $\bar n_e$.}
\label{fig:density}
\end{figure}

\section{Magnetic fields in filaments}
\label{sec:equipartition}

Equipartition with the thermal energy density in the filaments provides one reference scale for the magnetic fields,
\[
B_{\rm eq}
=
(8\pi N\Ne k_{\rm B}T)^{1/2},
\]
where $N\approx 1.93$ is the number of particles per electron in a fully ionised primordial plasma. At the resonance density, $\Ne=\Nres$, this gives $\BeqFiveHalf$\,nG at $T=10^{5.5}$\,K, the mass-weighted temperature of the widest TNG filaments \cite{Yang2025}, and $\BeqSix$\,nG at $10^6$\,K. Equipartition with bulk or turbulent motions gives
\[
B_{\rm kin}
=
(4\pi\rho v^2)^{1/2},
\]
where $\rho$ is the mass density of the plasma at the resonance density,
yielding $\BkinTwo$, $\BkinThree$, and $\BkinFive$\,nG for
$v=200$, $300$, and $500$\,km\,s$^{-1}$, respectively. Observations suggest that magnetic fields in filaments (bridges joining galaxy clusters) could be as high as $500$--$600$~nG \cite{Govoni2019, Brunetti2020}.

\section{The filament population from TNG100 simulations}
\label{sec:population}

\begin{table}[t]
\centering\small
\caption{Parameters of the TNG100 filament gas profile, from table~1 of ref.~\cite{Yang2025}. The central electron density $n_{e,0}$ is obtained from the fitted central gas density, assuming fully ionised primordial gas ($n_{e,0}=(\rho_{0,\rm fit}/\bar\rho_b)\,\bar n_e$, where $\bar\rho_b$ and $\bar n_e=2.41\times10^{-7}$\,cm$^{-3}$ are the mean baryon and electron densities at $z=0.03$, for cosmology $\Omega_b=0.0486$, $h=0.6774$, $X_H=0.76$).}
\label{tab:tng}
\begin{tabular}{lcccc}
\toprule
$\log_{10}(R_{\rm fil}/{\rm kpc})$ & $R_{\rm fil}$ [Mpc] & $\alpha$ & $\beta$ & $n_{e,0}$ [$10^{-7}$\,cm$^{-3}$]\\
\midrule
2.5--2.7 & 0.40 & 3.00 & 0.17 & 3.35\\
2.7--2.9 & 0.63 & 2.53 & 0.94 & 7.08\\
2.9--3.1 & 1.00 & 1.97 & 1.29 & 9.71\\
3.1--3.3 & 1.58 & 1.39 & 1.53 & 11.97\\
3.3--3.5 & 2.51 & 1.31 & 1.98 & 19.39\\
\bottomrule
\end{tabular}
\end{table}

\begin{figure}[t]
\centering
\includegraphics[width=0.75\textwidth]{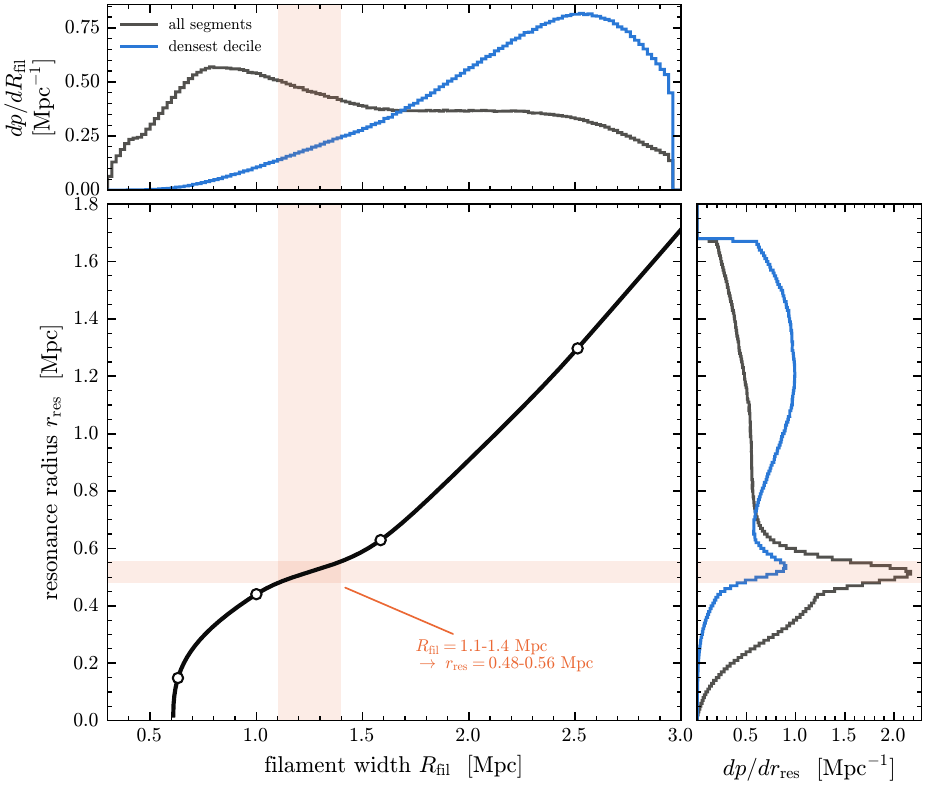}
\caption{Resonance radius versus filament width for the best-fit ALP mass. Main panel shows
$r_{\rm res}$ as a function of $R_{\rm fil}$, with the circles corresponding to the entries in table~\ref{tab:tng}. Top panel shows the $\Rfil$ distribution of all filament segments (grey) and of the densest decile (blue). The right panel shows the resulting distribution of $\rres$. The shaded bands highlight the region responsible for the peaked feature in the $\rres$ PDF.}
\label{fig:rresmap}
\end{figure}

Ref.~\cite{DominguezFeldman2025} selects the $10\%$ of filaments with the highest linear luminosity density of galaxies. From the TNG100 simulation we have the probability density function (PDF) of the profile parameter $R_{\rm fil}$ reproduced in the top panel of Fig.~\ref{fig:rresmap}. There is a large scatter in the linear stellar-mass density of the filament for a given $\Rfil$. We model the linear stellar-mass density by the median relation  \cite{Yang2025}, 
\begin{equation}
  \log_{10}\big(\eta_\star/M_\odot\,{\rm kpc}^{-1}\big)=a_\star\log_{10}(R_{\rm fil}/{\rm kpc})+b_\star,
  \qquad a_\star=2.535,\quad b_\star=-1.580,
  \label{eq:etastar}
\end{equation}
with the scatter around the median $\log_{10}\eta_\star$ modelled as a Gaussian with zero mean and standard deviation of $0.734$ dex, the mean of the error bars in Fig.~6 of \cite{Yang2025}. We first sample the $\Rfil$ distribution and draw  $10^8$ samples from it. Each filament is then assigned a linear stellar-mass density by randomly sampling the Gaussian scatter. We keep the $10^7$ samples with the largest values of $\eta_\star$. These are the filaments with $\log_{10}(\eta_\star/M_\odot\,{\rm kpc}^{-1})\ge7.54$, and they
form the densest decile population of the filaments used in this work. The $\Rfil$ PDF for the densest decile sample is also shown in the top panel of Fig.~\ref{fig:rresmap}.

The selected population is dominated by wide filaments. Its median width is
$\DecMed$\,Mpc, with $68\%$ of the filaments between $\DecLo$ and $\DecHi$\,Mpc, against a median of
$\AllMed$\, Mpc for all filaments. The other profile parameters are taken as fixed functions of $\Rfil$ using piecewise cubic Hermite interpolation in $\log\Rfil$ between the values in table~\ref{tab:tng}, with linear extrapolation of $\alpha$ and $n_{e,0}$ and constant $\beta$ beyond the tabulated range.  At the best-fit ALP mass, $\FracRes\%$ of the selected filaments reach the
resonance density and contribute to the signal. Fig.~\ref{fig:density}  shows the radial electron density profiles for a few values of $\Rfil$. The resonance radius $\rres$ where $\Ne=\Nres$ is a function of $\Rfil$ and marked in the figure by circles for the best-fit ALP mass, $\Ma=\mbest\times10^{-14}$\,eV.
We show $\rres$ as a function of $\Rfil$ in Fig.~\ref{fig:rresmap}. In our filament model, the curve flattens around $\rres=0.5~$Mpc. This results in an additional sharp peak in the PDF of $\rres$ (also shown in Fig.~\ref{fig:rresmap} for all samples as well as the densest decile samples) compared to the $\Rfil$ PDF. This feature, in turn, is responsible for the small feature in the stacked unbinned profiles of the CMB temperature decrement around $b=0.5~$Mpc. 

\section{Robustness of the results to the filament modelling}\label{app:robust}

We have chosen a model for the filament with a smooth density profile. Real filaments would exhibit inhomogeneities. However, the CMB-ALP resonant conversion depends only on the local density profile at the resonance density. Inhomogeneities in the filament away from resonance do not affect the signal. However, the inhomogeneities could result in multiple (more than two) resonant points as the CMB photons cross the filaments. We now argue that this should not significantly affect the main results either. For a filament with a smooth profile with size $L$ and resonant density $\Nres$, the gradient would be of order $\Nres/L$. If there are inhomogeneities on scale $h$ that cause the density to go above and below $\Nres$ along the photon path, each such feature results in two resonant points with gradients of order $\Nres/h$. The total number of such features would be on the order of $N\sim L/h$. Thus, the total accumulated conversion of photons given by simply adding up the probabilities $\propto 1/$gradient  is given by 
\begin{align}
P_{\rm total} \sim N \times \frac{\Nres/L}{\Nres/h}\times P_{\rm smooth} \sim P_{\rm smooth},
\end{align}
where $P_{\rm smooth}$ is the conversion probability without inhomogeneities. The increased number of resonant crossings compensates for the smaller probability of conversion at each crossing in the presence of inhomogeneities. Thus, our results are robust with respect to the detailed modelling of the filaments. This justifies our use of a smooth filament profile, informed by simulations. 
\end{document}